\documentclass[a4paper,12pt]{article}

\usepackage[T2A]{fontenc}
\usepackage[utf8]{inputenc}
\usepackage[english]{babel}

\usepackage{amsmath,amsfonts,amssymb,amsthm,mathtools}
\usepackage{graphicx}
\usepackage{geometry}
\usepackage{hyperref}

\renewcommand{\epsilon}{\ensuremath{\varepsilon}}
\usepackage{cite}
\usepackage{subcaption}

\usepackage{authblk}
\title{Impedance bunch lengthening and microwave instability simulations in the SRF ``SKIF'' storage ring vacuum chamber}

\author{M.\,A.~Baistrukov\footnote{E-mail: M.A.Baistrukov@inp.nsk.su} }
\author{M.\,A.~Skamarokha}

\affil{\small{Budker Institute of Nuclear Physics SB RAS, Russia, Novosibirsk, 630090}}
\affil{\small{Synchrotron Radiation Facility --- Siberian Circular Photon Source ``SKIF'', Russia, Koltsovo, 630090}}

\date{}

\begin{document}

\maketitle

\begin{abstract}
We analyzed bunch lengthening in the SRF ``SKIF'' (Siberian Circular Photon Source) storage ring caused by the longitudinal impedance of the vacuum chamber.
A numerical model of the longitudinal impedance was used for the simulations.
To account for high frequencies lying beyond the maximum frequency of the numerical model, we applied a broadband resonator model with an equivalent inductance.
Numerical modeling of the longitudinal dynamics was performed using the \texttt{elegant} code in single-bunch mode, with the simulated bunch containing one million macroparticles.
The study yielded the dependence of the bunch length and energy spread on the bunch current, as well as the microwave instability threshold current, determined solely by the longitudinal impedance.
\end{abstract}

\section{Introduction}
In modern cyclic accelerators, collective effects---in particular, those arising from the impedance of the vacuum chamber---play a significant role.
One such effect is the lengthening of the bunch as the bunch current increases.
Understanding this relationship is important for modern accelerators, as the bunch length directly influences key parameters such as beam lifetime, luminosity in colliders, and the duration of synchrotron radiation (SR) pulses in SR sources.
Moreover, certain components (such as stripline kickers and beam position monitors) can heat up significantly due to their interaction with the beam electromagnetic field.
The heating power is primarily determined by the average bunch current, the total beam current, and the bunch length.
Therefore, to calculate the heat balance of such vacuum chamber components, it is necessary to know the dependence of the bunch length on the bunch current, in order to correctly determine how the maximum allowable beam current depends on the bunch current.

The problem of calculating and simulating bunch length as a function of current can be isolated from all other collective effects arising from the vacuum chamber impedance and solved separately.
At low bunch currents, the bunch shape---and, consequently, the bunch length---is calculated using the Haissinski equation.
Once the bunch current exceeds a certain threshold, a microwave instability (MWI) occurs, leading to an increase in the mean relative energy spread of the bunch.
As a result, the bunch length grows more rapidly than would be predicted by the Haissinski equation.
While theoretical approaches can be used to estimate the threshold current and the rate at which the mean bunch length increases beyond the MWI threshold, the most accurate method remains the numerical simulation of the longitudinal beam dynamics within a cyclic accelerator.

This paper presents calculations and simulations of bunch lengthening caused by the longitudinal impedance of the vacuum chamber in the storage ring of the SRF~``SKIF'' (Siberian Circular Photon Source)---a new fourth-generation synchrotron radiation source located in the science town of Koltsovo, Novosibirsk Region.
A key feature of this SR source is its ultra-low design emittance of 75~pm$\cdot$rad, at a beam current of 400~mA and a particle energy of 3~GeV~\cite{SKIF_PRAB,SKIF_Crystal,SKIF_dynamic}.

In Section~\ref{Sec:Bunch_form}, we describe the dependence of the bunch shape on the vacuum chamber longitudinal impedance and the bunch current, and we also provide the fundamental formulas related to microwave instability.
Section~\ref{Sec:Simulation} presents the key parameters for the numerical simulation and discusses the simulation methodology.
Section~\ref{Sec:Results} presents the results of numerical simulations and compares these results with analytical estimates.
In Section~\ref{Sec:Discussion}, we discuss the results obtained, the validity of our approach, and ways to improve the accuracy of numerical simulations of the microwave instability and turbulent bunch lengthening.

\section{Equilibrium bunch shape}
\label{Sec:Bunch_form}

\subsection{Haissinski equation}
Below the microwave instability threshold, the bunch shape $\lambda(\tau)$ is determined by the Haissinski equation~\cite{Haissinski}:
\begin{equation}
    \label{eq:Haissinski_equation}
    \lambda(\tau) = K \mathrm{exp}\left[-\frac{\tau^2}{2 \sigma_0^2} - \frac{e I_b}{\eta E_0 \sigma_{\delta 0}^2} \int\limits_{-\infty}^{\tau} V(x) \mathrm{d}x\right],
\end{equation}
where $\tau$ is the longitudinal coordinate in units of time, counted opposite to the direction of bunch motion,
$\sigma_0$ is the natural bunch length in units of time,
$e$ is the elementary charge,
$I_b$ is the bunch current,
$\eta$ is the slip factor,
$E_0$ is the equilibrium energy of the particles,
$\sigma_{\delta 0}$ is the natural relative energy spread,
а $V(\tau)$ is the wake potential generated by the longitudinally distributed bunch:
\begin{equation}
    \label{eq:wake_potential}
    V(\tau)=\lambda(\tau)*W_\parallel(\tau),
\end{equation}
where $W_\parallel(\tau)$ is the longitudinal wake function of the vacuum chamber.
The coefficient $K$ is determined by the condition that the integral of $\lambda(\tau)$ is normalized to 1:
\begin{equation}
    \label{eq:lambda_norming}
    \int\limits_{-\infty}^{\infty}\lambda(\tau)\mathrm{d}\tau=1.
\end{equation}
Equation~\eqref{eq:Haissinski_equation} holds under the following assumptions:
\begin{enumerate}
\item We assume that the potential well created by the RF system has a parabolic shape.
\item We neglect the difference between the speed of the particles and the speed of light.
\end{enumerate}
Equation~\eqref{eq:wake_potential} implies that we consider only short-lived wake fields (so that a subsequent bunch does not affect a preceding one).
This approach works well if the influence of long-lived fields on the bunch shape is negligibly small.
We assume this to be the case and compare simulation results obtained both with and without accounting for long-lived wake fields.

Short-lived impedance (associated with short-lived wakefields) includes inductive, low-Q resonant impedance---specifically, a broadband resonator---as well as the impedance of the conductive vacuum chamber wall.

\subsection{Inductive impedance}
To calculate the cumulative effect of all high-frequency resonant impedance peaks on the bunch shape, one can use an inductive impedance model:
\begin{equation}
    \label{eq:Z_induct}
    Z_L(\omega)=i L \omega,
\end{equation}
where $L$ is the effective inductance of the vacuum chamber.
Introducing dimensionless variables, we rewrite Eq.~\eqref{eq:Haissinski_equation} for a purely inductive impedance:
\begin{equation}
    \label{eq:Haissinski_equation_L}
    \hat{\lambda}(\xi)=K_L \mathrm{exp}\left[-\frac{\xi^2}{2}-\hat{I} \hat{\lambda}(\xi)\right].
\end{equation}
Here $\hat{\lambda}(\xi)=\sigma_0 \lambda(\tau)$, $\xi=\tau/\sigma_0$, $K_L=\sigma_0 K$ and the dimensionless current of the bunch:
\begin{equation}
    \label{eq:I_n_def}
    \hat{I}=\frac{e I_b L}{\eta E_0 \sigma_{\delta 0}^2 \sigma_0}.
\end{equation}

In effect, equation~\eqref{eq:Haissinski_equation_L}, together with the normalization condition~\eqref{eq:lambda_norming}, defines a unique dependence of the dimensionless bunch shape $\hat{\lambda}(\xi)$ on the dimensionless current $\hat{I}$.
Thus, in the case of a purely inductive impedance, it is natural to treat the bunch lengthening as a function of $\hat{I}$.

\subsection{Broadband resonator}
Although the inductive impedance model is convenient, it does not satisfy the fundamental properties of impedance and cannot be used in numerical simulation.
For this reason, a broadband resonator model is used for calculations and numerical simulations.
If the inductive component is explicitly isolated, the impedance of a broadband resonator can be expressed as follows:
\begin{equation}
    \label{eq:Z_bb_def}
    Z_{\mathrm{BB}}(\omega)=\frac{i\, L\, \omega}{1-\omega^2/\omega_r^2+i\,\omega/\omega_r},
\end{equation}
where $\omega_r$ is the resonant angular frequency of the model.
The shunt resistance of such a resonator is $R_s=L \omega_r$.
At low frequencies ($\omega\ll\omega_r$), the model given by Eq.~\eqref{eq:Z_bb_def} behaves as an inductive impedance with very high accuracy.
Therefore, the dependence of the bunch lengthening factor on the bunch current is very close to that of a purely inductive impedance model, provided that the resonant frequency is much greater than the characteristic bunch frequency, i.e., $\omega_r \gg 1/\sigma_0$ (here, ``much greater'' implies a factor of a few; for instance, this condition can be roughly written as $\omega_r > 3/\sigma_0$).
For macroparticle simulation of bunch lengthening caused by potential-well distortion, we can employ a broadband impedance model with an arbitrary resonant frequency satisfying the condition.

Moreover, when the condition for the resonant frequency is met, the threshold for the microwave instability---as well as the nature of the turbulent bunch lengthening that occurs above this threshold---depends only weakly on the resonant frequency of the model defined by Eq.~\eqref{eq:Z_bb_def} (for a given equivalent inductance $L$), up to a sufficiently high frequency~\cite{MIW_BB_th}.
Thus, the use of a broadband impedance model in numerical simulations makes it possible to determine the bunch lengthening factor both below and above the microwave instability threshold.
It should be noted, however, that in an actual vacuum chamber, the inductive component arises from the cumulative effect of high-frequency, resonance-like modes.
This implies that even if the inductive component of a real vacuum chamber were known precisely, one could not guarantee that the microwave instability would emerge at the same bunch current as it would in a broadband impedance model with an equivalent inductance.
Nevertheless, in the absence of experimental data, the broadband impedance model serves as a suitable approximation for numerical impedance-based simulations.

An alternative approach is the numerical simulation of the short-range wake function for an ultra-short bunch.
In this case, we can obtain a numerical approximation of the impedance with a large frequency step, extending to high frequencies; this allows for the identification of the sources of inductance at low frequencies for each individual vacuum chamber component.
However, computing such a numerical impedance model requires significantly more time than computing a conventional model limited to a few characteristic bunch frequencies.

\subsection{Resistive-wall impedance}
Over a wide frequency range, the resistive-wall impedance of a circular vacuum chamber is given by~\cite{Chao1}:
\begin{equation}
    \label{eq:Z_RW_def}
    Z_{\mathrm{RW}}(\omega)=L_1 \sqrt{|\omega|}\left(1+i\,\mathrm{sign}(\omega)\right),
\end{equation}
where $L_1$ is a certain parameter that depends on the vacuum chamber geometry and the electrical conductivity of the wall material.
For a circular vacuum chamber of length $l_0$, internal radius $r_0$, and wall material electrical conductivity $\gamma_\sigma$, the parameter $L_1$ is expressed as follows:
\begin{equation}
    \label{eq:L_1_def}
    L_1=\frac{l_0}{2\pi c r_0 \sqrt{2\epsilon_0 \gamma_\sigma}},
\end{equation}
where $c$ is the speed of light and $\epsilon_0$ is the vacuum permittivity.
Equation~\eqref{eq:Z_RW_def} works well in the following frequency range:
\begin{equation}
    \label{eq:Z_RW_condition}
    \frac{\epsilon_0 c^2}{\gamma_\sigma r_0^2}\ll |\omega| \ll \left(\frac{\epsilon_0 c}{\gamma_\sigma r_0}\right)^{-1/3}\frac{c}{r_0}.
\end{equation}
For the SRF ``SKIF'' storage ring, the inner radius is $r_0 = 13.5$~mm along virtually the entire perimeter, and the electrical conductivity of the wall material is \hbox{$\gamma_\sigma = 3.1 \cdot 10^7$~S/m}.
Accordingly, the model works well in the frequency range \hbox{$22\,\text{Hz} \ll |f| \ll 1.9\,\text{THz}$}, where $f=\omega/(2\pi)$.
Thus, the model given by Eq.~\eqref{eq:Z_RW_def} fully covers the entire frequency range over which the simulation was performed.

In modern circular accelerators, the resistive-wall impedance can make a significant contribution to bunch lengthening caused by potential-well distortion in the regime below the microwave instability threshold.
Therefore, this type of impedance should be taken into account in simulations of the longitudinal beam dynamics.

\subsection{Final bunch shape}
The integral in Eq.~\eqref{eq:Haissinski_equation} can be rewritten as a convolution:
\begin{equation}
    \label{eq:bunch_potential_def}
    \int\limits_{-\infty}^{\tau} V(x) \mathrm{d}x = \lambda(\tau)*G(\tau),
\end{equation}
where the function $G(\tau)$ is related to the vacuum chamber impedance $Z_\parallel(\omega)$:
\begin{equation}
    \label{eq:G_def}
    G(\tau)=\frac{1}{2\pi}\int\limits_{-\infty}^{\infty} \frac{Z_\parallel(\omega)}{i\omega} e^{i\omega \tau}\mathrm{d}\omega.
\end{equation}
Accordingly, for the impedance given by Eq.~\eqref{eq:Z_RW_def} we obtain
\begin{equation}
    \label{eq:G_RW_def}
    G_{\mathrm{RW}}(\tau)=L_1\sqrt{\frac{2}{\pi}}\Theta(\tau)\frac{1}{\sqrt{\tau}},
\end{equation}
where $\Theta(\tau)$ is the Heaviside step function.
And for the broadband resonator model (Eq.~\eqref{eq:Z_bb_def}), we obtain
\begin{equation}
    \label{eq:G_bb_def}
    G_{\mathrm{BB}}(\tau)=\frac{L \omega_r^2}{\bar{\omega}}\Theta(\tau) e^{-\alpha \tau} \sin\left(\bar{\omega} \tau\right),
\end{equation}
where $\alpha=\omega_r/2$ and $\bar{\omega}=\sqrt{\omega_r^2-\alpha^2}$.

We now write the equation for the dimensionless bunch profile taking into account both the broadband resonator and resistive-wall impedances of the vacuum chamber:
\begin{equation}
    \label{eq:Haissinski_equation_bb_RW}
    \hat{\lambda}(\xi)=K_2\, \mathrm{exp}\left[-\frac{\xi^2}{2}-\hat{I} \hat{\lambda}(\xi)*\hat{G}_2(\xi)\right].
\end{equation}
The same notation is used here as for Eq.~\eqref{eq:Haissinski_equation_L}.
The factor $K_2=\sigma_0 K$ differs from $K_L$ in that it is defined for a different dependence of the bunch shape on the current.
The function $\hat{G}_2(\xi)$ incorporates the contributions of the broadband resonator and resistive-wall impedances of the vacuum chamber:
\begin{equation}
    \label{eq:G_hat_2}
    \hat{G}_2(\xi)=\frac{2\sqrt{3}}{3}\hat{\omega}_r\Theta(\xi) e^{-\hat{\omega}_r \xi/2} \sin\left(\sqrt{3} \hat{\omega}_r \xi/2\right) +
    r_{w}\sqrt{\frac{2}{\pi}}\Theta(\xi)\frac{1}{\sqrt{\xi}}.
\end{equation}
Here, $\hat{\omega}_r=\omega_r \sigma_0$ is the dimensionless resonant frequency that describes the equivalence of the models.
The dimensionless parameter $r_w$ represents the ratio of the contribution of the resistive-wall impedance to that of the inductive impedance to bunch lengthening caused by potential-well distortion:
\begin{equation}
    \label{eq:r_w_def}
    r_{w}=\frac{L_1\sqrt{\sigma_0}}{L}.
\end{equation}
Taking the limit $\hat{\omega}_r\to\infty$ with $r_{w}=0$ reduces Eq.~\eqref{eq:Haissinski_equation_bb_RW} to Eq.~\eqref{eq:Haissinski_equation_L}.

\subsection{Theoretical estimates for MWI}
Theoretically, the threshold current for microwave instability in a broadband impedance model can be estimated using the Boussard criterion for an unbunched beam~\cite{Chao2}.
By expressing the classical formula in terms of the root-mean-square energy spread, the threshold can be rewritten in our notation as:
\begin{equation}
    \label{eq:I_hat_th}
    \hat{I}_{\mathrm{th}}=8\ln 2.
\end{equation}

Above the MWI threshold current, the bunch energy spread can be estimated using an approximate formula~\cite{Hofmann_LEP_MWI}.
This expression can be rewritten in our notation as follows:
\begin{equation}
    \label{eq:simga_MWI_len}
    \left(\frac{\sigma_\delta}{\sigma_{\delta 0}}\right)^3=\frac{\hat{I}}{\hat{I}_c}.
\end{equation}
In the classical approach, it is assumed that $\hat{I}_c\approx\sqrt{2\pi}$.
However, $\hat{I}_c$ may be a model-dependent parameter, so its value should be verified based on simulation results.

Above the MWI threshold, the bunch length is obtained by first calculating the equilibrium bunch length corresponding to the energy spread $\sigma_\delta$ and then multiplying it by the bunch lengthening factor evaluated at $\hat{I}_c$.

\section{Numerical simulation and methodology}
\label{Sec:Simulation}
\subsection{Storage ring parameters and impedance model}
Table~\ref{tab:parameters} lists the main parameters of the SKIF storage ring used for the simulations.
In the table, $U_0$ represents the energy lost by a particle per revolution due to synchrotron radiation, $f_\mathrm{rf}$ is the frequency of the main RF system, $V_\mathrm{rf}$ is the voltage amplitude of the RF system, and $\delta_\mathrm{rf}$ is the RF acceptance.

\begin{table}[h]
\caption{Main parameters of the SKIF storage ring.}
\label{tab:parameters}
\begin{center}
\begin{small}
	\begin{tabular}{|c|c|}
		\hline
		$E_0$, GeV          & 3       \\ \hline
		$\eta$                & $7.64 \cdot 10^{-5}$ \\ \hline
		$\sigma_{\delta 0}$ & $1.03 \cdot 10^{-3}$ \\ \hline
		$U_0$, MeV/turn   & $0.531$      \\ \hline
		$f_\mathrm{rf}$, MHz         & $357$     \\ \hline
		$V_\mathrm{rf}$, MV      & $1.02$      \\ \hline
		$\delta_\mathrm{rf}$, \%  & $4.00$       \\ \hline
		$\nu_s$              & $1.41 \cdot 10^{-3}$ \\ \hline
		$\sigma_{z0}$, mm  & $4.22$    \\ \hline
		$I_b/\hat{I}$, mA      & $0.236$   \\ \hline
		$L$, nH             & $14.6$    \\ \hline
		$L_1$, $\mathrm{\mu\Omega}\sqrt{\text{s}}$ & $861$     \\ \hline
		$r_w$               & $0.222$   \\ \hline
	\end{tabular}
\end{small}
\end{center}
\end{table}

\begin{figure}[h]
    \centering
    \includegraphics[scale=1]{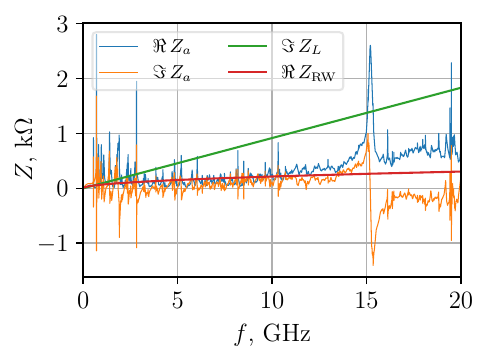}
    \caption{Components of the longitudinal impedance of the SKIF storage ring vacuum chamber. $Z_a$ denotes the residual impedance. The sum of all three components yields the total longitudinal impedance model.}
    \label{fig:Impedance}
\end{figure}

Figure~\ref{fig:Impedance} shows the components of the longitudinal impedance model of the SKIF storage ring vacuum chamber.
Here, $Z_a$ denotes the residual impedance obtained by subtracting the inductive and resistive-wall contributions from the total impedance model.

The current total impedance model includes the impedance of the main RF system resonators (excluding the fundamental mode), flange connections, beam position monitors, bellows, pumping ports, stripline kickers, transitions involving diameter changes in the beam injection section, and the resistive walls of the vacuum chamber.

\subsection{Method of numerical simulation}
We performed the simulations using the \texttt{elegant} code~\cite{elegant}, specifically employing its parallel CPU version, \texttt{Pelegant}~\cite{pelegant}.
Since we considered only longitudinal dynamics, to speed up the simulations, the storage ring elements were replaced by a single \texttt{ILMATRIX} (Individualized Linear MATRIX) element, which performs turn-by-turn recalculation of individual macroparticle coordinates, accounting for both chromatic effects and effects depending on the betatron oscillation amplitude.
The effects of synchrotron radiation and quantum excitation were included in the simulation via the \texttt{SREFFECTS} element.
To account for the broadband resonator and resistive-wall impedances, the \texttt{WAKE} element was used, which simulates the integrated longitudinal wake of a structure and takes the time-dependent Green's function (wake function) as input.
The impedance was introduced at the beginning of the simulation without a gradual ramp-up.
To account for the remaining impedance, we used the \texttt{ZLONGIT} element, which simulates longitudinal impedance and takes the frequency dependence of the impedance as input.
The simulated bunch consisted of one million macroparticles.

The simulations were carried out for three impedance models: the broadband resonator (BB), the broadband resonator with resistive-wall impedance (BB+RW), and the full model that also included a low-frequency component (up to 20 GHz) derived from the numerical impedance model.

\subsection{Selection of the resonant frequency for the broadband impedance model}
\label{subsec:f_max}
A critical aspect of macroparticle-based numerical simulations is the selection of an appropriate frequency range for the impedance model, which depends on the chosen number of macroparticles.
Conversely, if a numerical impedance model has been calculated up to a high frequency, it is essential to correctly choose the number of macroparticles used in the simulations.

When calculating the effect of a wake function on a particle bunch, numerical simulation codes determine the longitudinal bunch profile using a histogram.
The bin width used in this calculation defines the maximum frequency that the bunch profile can resolve.
However, an excessively small bin width can introduce significant numerical noise into the bunch profile, leading to unphysical simulation results.
To accurately simulate wakefield effects on the bunch, a near-optimal bin width must be used.
For a normal distribution, we can determine the optimal bin width $h_0$ by using, for example, Scott's rule:
\begin{equation}
    \label{eq:Scott_rule}
    h_0=\left(\frac{24\sqrt{\pi}}{N_b}\right)^{1/3}\sigma_0\approx 3.49 \frac{\sigma_0}{N_b^{1/3}},
\end{equation}
where $N_b$ is the number of macroparticles used in the simulation.
In our case $N_b=10^6$.

As a practical criterion for the broadband impedance model, the resonant frequency $f_r$ should be at least 10 times lower than the maximum frequency resolved by the histogram.
Then, taking into account the previously established lower bound for \hbox{$\omega_r=2\pi f_r$}, we obtain the following range of permissible values:
\begin{equation}
    \label{eq:f_r_rule}
    \frac{3}{2\pi\sigma_0}<f_r<\frac{1}{20 h_0}.
\end{equation}
In our case, for the resonant frequency of the broadband model, we obtain \hbox{$34~\text{GHz} < f_r < 100~\text{GHz}$} (values rounded to two significant figures).

In this frequency range, for the broadband impedance model, the MWI threshold current and the turbulent lengthening rate behave similarly for equal inductances $L$.
Therefore, we select the broadband impedance model with a resonant frequency $f_r = 80~\text{GHz}$ as our base model.
Throughout the remainder of this paper, the term ``base model'' refers specifically to this choice.
For further verification, we also perform numerical simulations using a broadband impedance model with a resonant frequency $f_r = 50~\text{GHz}$.
This allows us to compare how the results change when the resonant frequency is reduced.

\subsection{Generation of initial bunches}
We sought to reduce the time required for the bunch to reach an equilibrium or quasi-equilibrium state.
To achieve this, the initial bunch must have a distribution close to the equilibrium one.
For a bunch with a current below the MWI threshold, this can be easily accomplished using the Haissinski equation.
For a bunch in the turbulent-lengthening regime, it is necessary to know the mean energy spread of the bunch.
In that case, one can generate a bunch in phase space by replacing the equilibrium energy spread with this mean value.

\begin{figure}[h]
    \centering
    \includegraphics[scale=1]{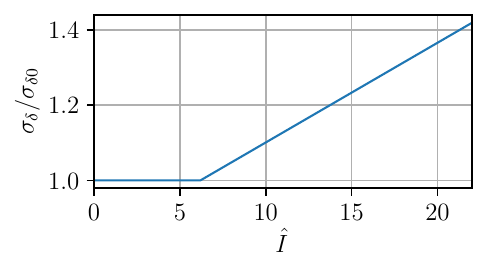}
    \caption{Dependence of the energy spread on the bunch current used to generate the initial bunch distribution in longitudinal phase space.}
    \label{fig:Sigma_delta_init}
\end{figure}

We decided to construct a simple model of the initial energy spread, consisting of a constant value below a certain bunch current and a linear increase above it.
To do this, we approximately determined the MWI threshold using several preliminary simulations.
Next, we ran simulations at the maximum planned bunch current of $5~\text{mA}$ and roughly estimated the increase in the bunch energy spread.
We then defined the resulting piecewise-linear model of the initial energy spread, shown in Fig.~\ref{fig:Sigma_delta_init}, and used it to generate the initial bunch distribution in phase space.

Since we assume that the microwave instability arises solely from the broadband resonator, the interpolation for the energy spread was performed only for the case of the pure broadband resonator and was subsequently used for all other impedance models.

\subsection{Shot noise effects}
The microwave instability arises when two oscillation modes become coupled at a certain current, and, consequently, one of these modes acquires a positive growth rate.
If this growth rate is sufficiently large, the unstable mode develops.
Moreover, even if the unstable mode emerges at frequencies significantly higher than the characteristic frequency of the bunch, it still has a substantial ``seed''---owing to the discrete nature of electric charge, the bunch spectrum contains white noise, which serves as the initial excitation for it.
Due to the nonlinear nature of the process, near the MWI threshold current, the unstable mode may evolve into a quasi-stationary state, since the instability growth rate decreases as the mode amplitude increases.

As the current increases further, the processes of mode excitation and damping begin to alternate.
This causes the bunch energy spread to fluctuate within a finite range.
Consequently, when examining the rms energy spread over multiple turns, we observe a noticeable spread in these values.

Below the MWI threshold, the particle energy should follow a Gaussian distribution.
Since the simulation is performed using macroparticles, the calculated standard deviation exhibits a certain degree of scatter associated with shot noise.
We denote the rms deviation of $\delta$, calculated using macroparticles, as $s_\delta$.
For a bunch consisting of $N_b$ macroparticles, the quantity $\sqrt{N_b} {s}_{\delta}/\sigma_{\delta 0}$ follows a $\chi(N_b)$ distribution, assuming a zero-mean Gaussian distribution for $\delta$.
Since the number of macroparticles is large ($N_b=10^6$), the variance of the $\chi(N_b)$ distribution is $\sigma_{\chi}^2\approx 1/2$ with very high accuracy.
Therefore, the standard deviation of ${s}_{\delta}/\sigma_{\delta 0}$ is given by $\sigma[{s}_{\delta}/\sigma_{\delta 0}]=1/\sqrt{2 N_b}$.
In effect, this represents our error in determining the bunch energy spread due to shot noise.

\section{Obtained data}
\label{Sec:Results}

\subsection{Dependence of bunch length and energy spread on number of turns in the regime of turbulent lengthening}
\begin{figure}[h]
    \centering
    \begin{picture}(0.5\textwidth ,0.48\textwidth)(0,0)
    \put(0,0){
    \includegraphics{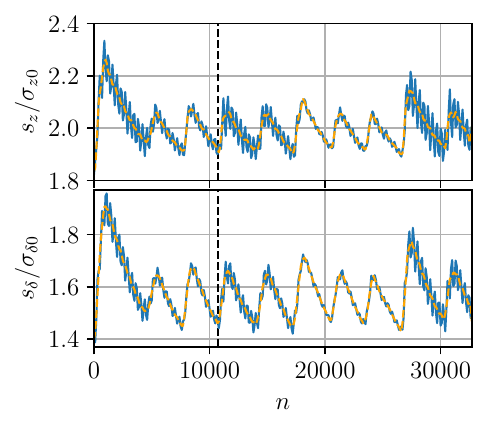}}
    \put(0.18\textwidth ,0.41\textwidth ){\makebox(0,0)[cb]{(a)}}
    \put(0.18\textwidth ,0.23\textwidth ){\makebox(0,0)[cb]{(b)}}
    \end{picture}
    \caption{Dependence of normalized bunch length (a) and normalized energy spread (b) on turn number for $\hat{I}=22$. Results of simulation are shown by the solid line. Smoothed results are shown by the dashed line. The dashed vertical line shows longitudinal radiation damping time in turns $\tau_s f_0$.}
    \label{fig:MWI_turn_dep}
\end{figure}

Figure~\ref{fig:MWI_turn_dep} shows the dependencies of the normalized bunch length and energy spread on the number of turns at the dimensionless bunch current $\hat{I}=22$.
The simulation of a broadband model of impedance with $f_r=80$~GHz was performed using \texttt{elegant}. 
At this value of current, a well-developed microwave instability is observed.
The bunch energy spread $s_\delta$ is noticeably higher than the natural energy spread $\sigma_{\delta 0}$.

Under such turbulent lengthening, a bunch has no equilibrium state.
The bunch gradually shrinks in phase space due to radiation damping, which is evidenced by the simultaneous decrease in both the bunch length and the energy spread in Fig.~\ref{fig:MWI_turn_dep}.
When the bunch becomes sufficiently small in longitudinal phase space, a certain oscillation mode is excited with a high growth rate, leading to an explosive increase in the bunch dimensions in phase space.
Then, the bunch starts to shrink again due to radiation damping, and this cycle repeats.
Moreover, these bursts and decays are somewhat stochastic due to the random nature of the initial seed from which the unstable mode develops.
Thus, these sawtooth-like oscillations in the bunch length and energy spread are quasi-periodic, since their maximum and minimum values vary from cycle to cycle, as does the oscillation period itself.

During bursts of unstable modes, we also occasionally observe the emergence of dipole oscillations.
During the simulations in \texttt{elegant}, the bunch parameters were recorded every 100 turns.
Therefore, to smooth out the dipole oscillations in the results, we applied a third-order, 7-point Savitzky--Golay filter.
These parameters provided the best smoothing for our data.
The smoothed dependencies are shown in Fig.~\ref{fig:MWI_turn_dep} by the dashed lines.

Since we only roughly estimated the initial phase-space distribution to approximate the expected behavior, we must allow the bunch profile to evolve into its true equilibrium or quasi-equilibrium state.
In our case, we start to consider the data after the number of turns equal to the longitudinal radiation damping time $\tau_s f_0 \approx 10700$.
The vertical dashed line in Fig.~\ref{fig:MWI_turn_dep} shows this number of turns.

\subsection{Dependence of bunch length and energy spread on dimensionless current}
In this subsection, we discuss in detail the calculated dependence of the bunch lengthening and energy spread on the bunch current for the broadband impedance model with a resonant frequency $f_r=80$~GHz.
At a low bunch current, when there is no well-developed microwave instability, the calculation error of the longitudinal bunch parameters is determined by shot noise.
Since the particle energy follows a Gaussian distribution to a good approximation, the expected relative error in determining the energy spread is $1/\sqrt{2 N_b}$.
Although the longitudinal distribution differs somewhat from a Gaussian one, we assume the same relative error for the bunch length.

\begin{figure}[h]
    \centering
    \begin{picture}(0.5\textwidth ,0.48\textwidth)(0,0)
    \put(0,0){
    \includegraphics{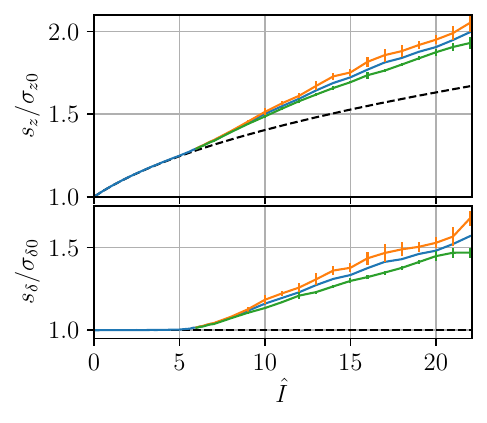}}
    \put(0.16\textwidth ,0.41\textwidth ){\makebox(0,0)[cb]{(a)}}
    \put(0.16\textwidth ,0.20\textwidth ){\makebox(0,0)[cb]{(b)}}
    \end{picture}
    \caption{Dependence of the normalized bunch length (a) and the normalized energy spread (b) on the dimensionless bunch current $\hat{I}$. The dashed lines show the analytical dependencies in the absence of MWI. The central lines show the average values, while the upper and lower lines show the maxima and minima with their rms deviations, respectively.}
    \label{fig:MWI_BB_80_dep}
\end{figure}

When the bunch current is high enough, quasi-periodic oscillations of length and energy spread start.
The contribution of oscillations to the spread in values becomes decisive compared to the numerical noise caused by the finite number of macroparticles.
It is important to note that it would be incorrect to characterize this spread in values as a random error, since it is caused by a physical process.
That is why we decided to characterize such oscillations by the mean values and rms deviations of the maxima and minima of the smoothed dependencies over each quasi-period.
Figure~\ref{fig:MWI_BB_80_dep} shows the dependencies of the bunch length (a) and energy spread (b) on the dimensionless current $\hat{I}$ for the chosen impedance model.
Analytical dependencies without MWI are shown by the dashed lines.
For the bunch length, this dependence represents the rms deviation calculated from the equilibrium bunch profile obtained by solving the Haissinski equation~\eqref{eq:Haissinski_equation}.
For the energy spread, it is simply a horizontal line at unity.
The central (blue) curve in each panel shows the averaged value of the corresponding quantity.
The upper and lower lines show the mean maxima and minima of the smoothed dependence on the number of turns.
The size of error bars on these lines indicates the standard deviation of the corresponding local extrema within a quasi-period.

At low bunch current values ($\hat{I} \lesssim 5$), the microwave instability does not develop and the bunch lengthening almost perfectly coincides with the analytical dependence.
Above a certain current value, the energy spread begins to increase with the bunch current.
At the same time, quasi-periodic oscillations of the energy spread---and, consequently, of the bunch length---begin.
For the majority of the simulated values of $\hat{I}$ in the turbulent-lengthening regime, the rms deviation of the minima over a quasi-period is noticeably lower than that of the maxima, which can be explained by the fact that, at a fixed current, the strong instability sets in at approximately the same bunch dimensions in phase space.

In order to rigorously define the threshold current for the microwave instability, we must introduce an unambiguous criterion for the threshold.
As the first method to determine the MWI threshold, we choose the increase of energy spread by 1\% higher than the natural energy spread.
We denote the determined threshold current as $\hat{I}_1$.
This threshold, on the one hand, is significantly lower than the characteristic energy spread for most of the studied range of currents.
On the other hand, this threshold is $\sqrt{2 N_b}/100\approx14$ times higher than the error in determining the bunch energy spread, which eliminates the possibility of accidentally crossing the threshold value.

\begin{figure}[h]
    \centering
    \begin{picture}(0.5\textwidth ,0.48\textwidth)(0,0)
    \put(0,0){
    \includegraphics{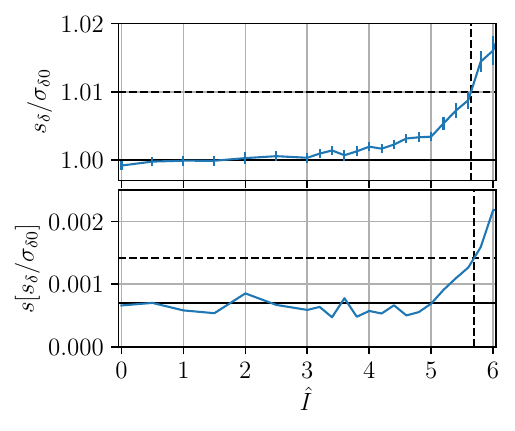}}
    \put(0.18\textwidth ,0.41\textwidth ){\makebox(0,0)[cb]{(a)}}
    \put(0.18\textwidth ,0.23\textwidth ){\makebox(0,0)[cb]{(b)}}
    \end{picture}
    \caption{Dependence of the normalized bunch energy spread (a) and the estimated rms deviation of the energy spread (b) on the dimensionless bunch current $\hat{I}$. The horizontal dashed lines show the chosen threshold levels. The vertical dashed lines show the calculated values of the threshold bunch current.}
    \label{fig:MWI_BB_80_I_th}
\end{figure}

We base the second method for determining the MWI threshold current on the onset of quasi-periodic oscillations in the turbulent-lengthening regime.
Using the energy spread values for turns after $\tau_s f_0$, we evaluate the rms deviation from the mean energy spread, $s[{s}_{\delta}/\sigma_{\delta 0}]$.
When this quantity exceeds twice the random error, $\sqrt{2/N_b}$, we record the corresponding dimensionless current and denote it as $\hat{I}_2$.
Thus, $\hat{I}_2$ represents the MWI threshold current obtained by the second method.
Figure~\ref{fig:MWI_BB_80_I_th} shows the dependencies of the bunch energy spread and the value $s[{s}_{\delta}/\sigma_{\delta 0}]$ for the broadband impedance model with $f_r=80$~GHz.
The horizontal solid lines indicate expected values in the absence of instabilities.
The horizontal dashed lines show the previously mentioned threshold values for the corresponding quantities.
The vertical dashed lines show the calculated threshold values of the dimensionless current.
For the impedance model under consideration, we obtained $\hat{I}_1 = 5.64 \pm 0.05$ and $\hat{I}_2=5.69$.
Unfortunately, it is difficult to reliably evaluate the error for $s[{s}_{\delta}/\sigma_{\delta 0}]$, hence, the values for $\hat{I}_2$ are presented without error bars.
We use it as an additional method of qualitative evaluation.

From Fig.~\ref{fig:MWI_BB_80_I_th}(a), we conclude that at low currents ($\hat{I}<3$)  no notable features occur that would require further macroparticle simulations.
The energy spread $s_\delta$ coincides with the expected energy spread $\sigma_{\delta 0}$ up to the computational error.
At the same time, as can be seen in Fig.~\ref{fig:MWI_BB_80_dep}(a), the bunch lengthening also coincides with the analytical one.
Thus, numerical simulations in this current range are unnecessary, and all subsequent simulations were performed for $\hat{I}\geq3$.

\subsection{Accounting for the rest impedance of the numerical impedance model}
\label{subsec:Z_other}
\begin{figure}[h]
    \centering
    \begin{picture}(1\textwidth ,0.57\textwidth)(0,0)
    \put(0,0){
    \includegraphics{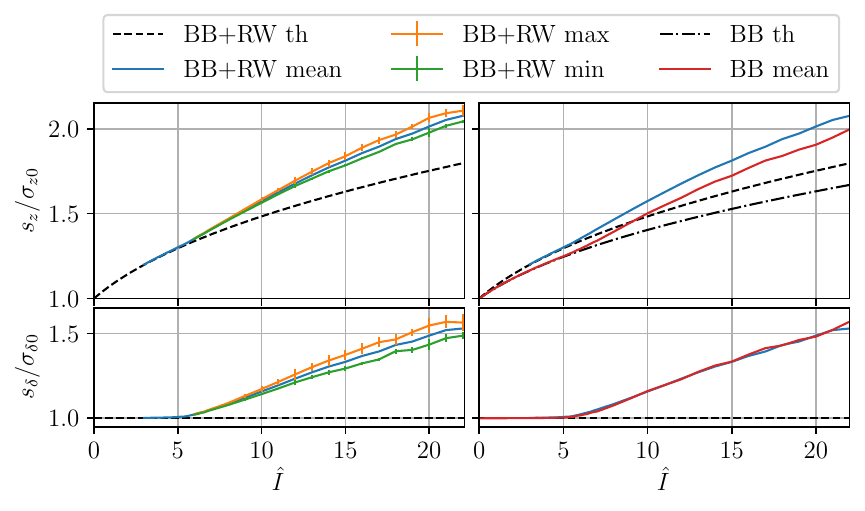}}
    \put(0.16\textwidth ,0.415\textwidth ){\makebox(0,0)[cb]{(a)}}
    \put(0.16\textwidth ,0.19\textwidth ){\makebox(0,0)[cb]{(b)}}
    \put(0.58\textwidth ,0.415\textwidth ){\makebox(0,0)[cb]{(c)}}
    \put(0.58\textwidth ,0.19\textwidth ){\makebox(0,0)[cb]{(d)}}
    \end{picture}
    \caption{Dependencies of the normalized bunch length (a, c) and the normalized energy spread (b, d) on the dimensionless bunch current $\hat{I}$. The left plots (a, b) show the dependencies for the combined model of the broadband resonator and the resistive-wall impedance (BB+RW), while the right plots (c, d) show a comparison of their mean values with those for the broadband resonator model.}
    \label{fig:MWI_BB_RW_80_dep}
\end{figure}

In the next stage of lengthening simulation we also took into account the impedance of the resistive wall.
The equilibrium bunch profile was obtained by numerically solving Eq.~\eqref{eq:Haissinski_equation_bb_RW}.
The simulation results for this combined model are shown in Fig.~\ref{fig:MWI_BB_RW_80_dep}.
On the left side of the figure, dependencies of mean, maximum, and minimum values for a quasi-period are shown.
The same as in the case of broadband resonator, error bars of maximum and minimum values indicate the rms deviation of local extrema on the quasi-period.
Both plots on the right (Fig.~\ref{fig:MWI_BB_RW_80_dep}c, d) show mean values of bunch length and energy spread for both models.
It is evident that in the case of the combined model the bunch elongates faster with current, which is due to an additional contribution from the impedance of the resistive wall to the bunch lengthening, occurring via the potential well distortion.
At the same time, the energy spread for these two models coincides with goof accuracy.

For the combined model, we also calculated the values of threshold currents:
\hbox{$\hat{I}_1=5.32 \pm 0.15$} and $\hat{I}_2=5.71$.
An increase in the energy spread in small currents occurs a bit faster in this case, giving a lower value of $\hat{I}_1$ than in the case of the impedance of a broadband resonator alone.
Still, the dependence of energy spread on studied range of currents almost fully coincides with dependence for the broadband resonator model. 
This means that the impedance of the broadband resonator is primarily responsible for the turbulent lengthening.
This assertion is further supported by the fact that, for the combined case, the threshold current $\hat{I}_2$ turned out to be very close to the corresponding value for the broadband impedance model.

\begin{figure}[h]
    \centering
    \begin{picture}(1\textwidth ,0.57\textwidth)(0,0)
    \put(0,0){
    \includegraphics{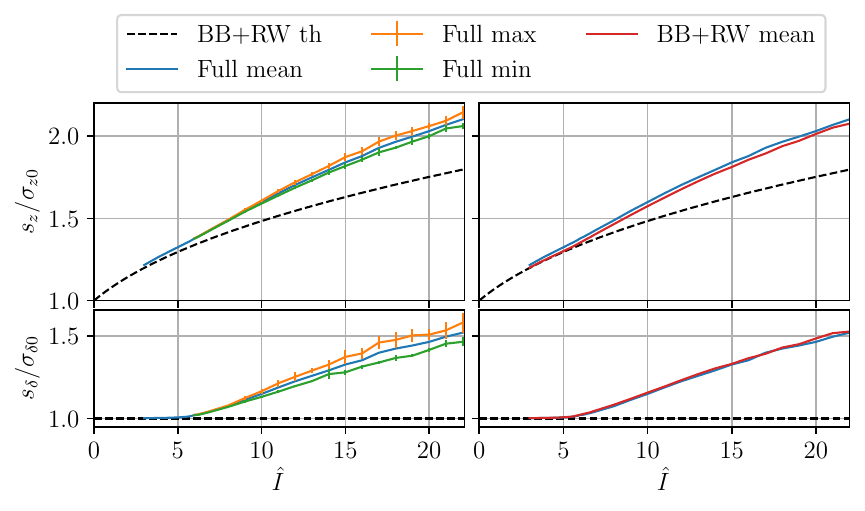}}
    \put(0.16\textwidth ,0.41\textwidth ){\makebox(0,0)[cb]{(a)}}
    \put(0.16\textwidth ,0.19\textwidth ){\makebox(0,0)[cb]{(b)}}
    \put(0.58\textwidth ,0.41\textwidth ){\makebox(0,0)[cb]{(c)}}
    \put(0.58\textwidth ,0.19\textwidth ){\makebox(0,0)[cb]{(d)}}
    \end{picture}
    \caption{Dependencies of the normalized bunch length (a, c) and the normalized energy spread (b, d) on the dimensionless bunch current $\hat{I}$. The left plots (a, b) show the dependencies for the full impedance model, which includes the broadband resonator, the resistive-wall impedance, and the rest of the numerical impedance (Full), while the right plots (c, d) show a comparison of their mean values with those for the combined impedance model (BB+RW).}
    \label{fig:MWI_BB_RW_80_dir_dep}
\end{figure}

Next, to account for the full impedance model, we added the remaining numerical impedance to the combined model.
Figure~\ref{fig:MWI_BB_RW_80_dir_dep} shows the simulation results for the full impedance model (denoted Full), as well as a comparison of it with the combined model.
Adding the remaining part of the impedance led to a further increase in the length of a bunch in the studied current range by an average of 1.6\%.
The dependence of the bunch energy spread on the bunch current coincides with the case of the combined model with good accuracy (Fig.~\ref{fig:MWI_BB_RW_80_dir_dep}d).

For the full model of the impedance, we calculated threshold currents mentioned above: $\hat{I}_1=5.44\pm 0.12$ and $\hat{I}_2=5.82$.
The threshold current $\hat{I}_1$ coincides with threshold currents for both cases of the full and combined impedance models.
Also, the threshold current $\hat{I}_2$ turned out to be close enough to the previous case.
Consequently, accounting for the remaining part of the numerical impedance model yields only a slight increase in length and does not affect the development of the MWI.

\subsection{Additional simulations}
\begin{figure}[h]
    \centering
    \begin{picture}(1\textwidth ,0.57\textwidth)(0,0)
    \put(0,0){
    \includegraphics{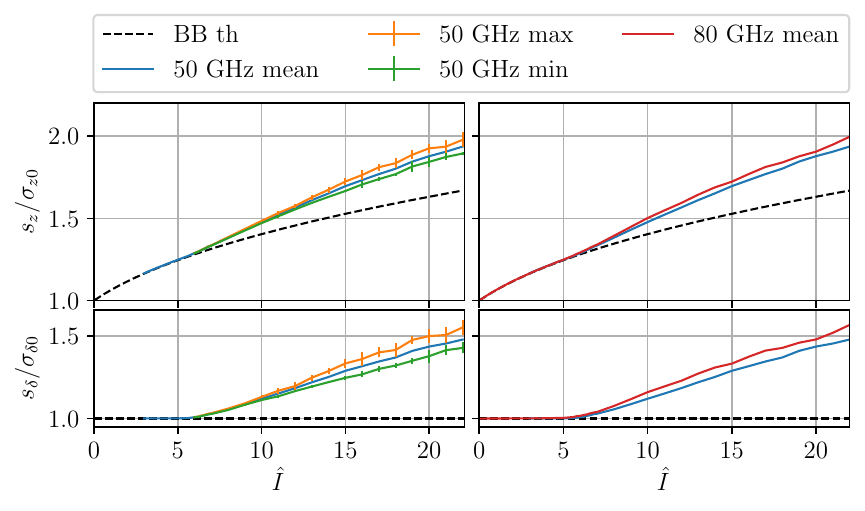}}
    \put(0.16\textwidth ,0.41\textwidth ){\makebox(0,0)[cb]{(a)}}
    \put(0.16\textwidth ,0.19\textwidth ){\makebox(0,0)[cb]{(b)}}
    \put(0.58\textwidth ,0.41\textwidth ){\makebox(0,0)[cb]{(c)}}
    \put(0.58\textwidth ,0.19\textwidth ){\makebox(0,0)[cb]{(d)}}
    \end{picture}
    \caption{Dependencies of the normalized bunch length (a, c) and the normalized energy spread (b, d) on the dimensionless bunch current $\hat{I}$. The left plots (a, b) show the dependencies for the broadband resonator model with $f_r=50$~GHz, while the right plots (c, d) show a comparison of their mean values with those for the base broadband impedance model with $f_r=80$~GHz.}
    \label{fig:MWI_BB_50_dep}
\end{figure}

In order to verify that a change in $\hat{\omega}_r$ would not lead to a significant shift of the MWI threshold current or the nature of turbulent lengthening, we performed additional simulations using \texttt{elegant} with a resonant frequency $f_r=50$~GHz.
Figure~\ref{fig:MWI_BB_50_dep} shows the dependence of the bunch length (a) and the energy spread (b) on the dimensionless bunch current $\hat{I}$ for the broadband model with $f_r=50~\text{GHz}$, as well as a comparison with the $f_r=80~\text{GHz}$ broadband impedance model (c, d).

For a lower resonant frequency of broadband resonator, the growth rate of length and energy spread in the turbulent lengthening regime was found to be a bit lower than for higher resonant frequency.
This also led to a positive shift in bunch threshold current $\hat{I}_1=6.14\pm 0.14$, although the current $\hat{I}_2=5.83$ turned out to be quite close to the previous case.

\begin{figure}[h]
    \centering
    \begin{picture}(1\textwidth ,0.57\textwidth)(0,0)
    \put(0,0){
    \includegraphics{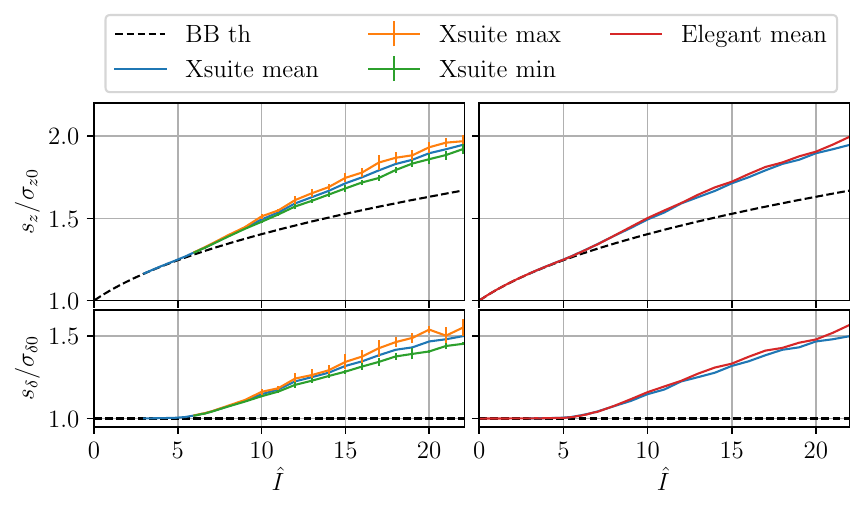}}
    \put(0.16\textwidth ,0.41\textwidth ){\makebox(0,0)[cb]{(a)}}
    \put(0.16\textwidth ,0.19\textwidth ){\makebox(0,0)[cb]{(b)}}
    \put(0.58\textwidth ,0.41\textwidth ){\makebox(0,0)[cb]{(c)}}
    \put(0.58\textwidth ,0.19\textwidth ){\makebox(0,0)[cb]{(d)}}
    \end{picture}
    \caption{Dependencies of the normalized bunch length (a, c) and the normalized energy spread (b, d) on the dimensionless bunch current $\hat{I}$ for the base broadband impedance model. The left plots (a, b) show the dependencies obtained using Xsuite, while the right plots (c, d) show a comparison of their mean values with those obtained using \texttt{elegant}.}
    \label{fig:MWI_BB_xsuite}
\end{figure}

To further verify the results obtained with \texttt{elegant}, we also performed simulations using Xsuite~\cite{xsuite}.
Figure~\ref{fig:MWI_BB_xsuite} shows the Xsuite simulation results for the main broadband impedance model, as well as a comparison of these results with the \texttt{elegant} simulation results for the same model.

From the comparison plots (Fig.~\ref{fig:MWI_BB_xsuite}c, d), it is evident that both macroparticle simulation codes yield similar results.
Still, on average, Xsuite results show a bit less elongation and greater increase in the bunch energy spread.
For the previously introduced threshold currents, we obtained the following values: $\hat{I}_1=5.51\pm0.05$, $\hat{I}_2=6.13$.
The value of $\hat{I}_1$ turned out to be a bit smaller than in the case of \texttt{elegant}, and at the same time, the value of $\hat{I}_2$, on the contrary, turned out to be greater.

\subsection{Comparison with analytical estimates}

Table~\ref{tab:I_th_num} presents the obtained values of the threshold currents $\hat{I}_1$ and $\hat{I}_2$ for all studied impedance models.
Although we cannot reliably estimate the error in determining $\hat{I}_2$, it is evident from the results in the table that this threshold current remains qualitatively consistent across all considered models.
Similarly, the values of the threshold current $\hat{I}_1$ are generally consistent with each other.
The only value of $\hat{I}_1$ that considerably differs from the others corresponds to the broadband impedance model with the lower resonant frequency.
This is expected, given that although the threshold current and the turbulent growth rate for different resonant frequencies are similar in the chosen frequency range, they still differ slightly. 
Moreover, all obtained values are close to the analytical estimate based on the Boussard criterion, $\hat{I}_\mathrm{th}= 8\ln 2$.

\begin{table}[h]
    \caption{Comparison of the dimensionless MWI threshold currents of the bunch.}
    \label{tab:I_th_num}
        \begin{center}
        \begin{small}
            \begin{tabular}{|c|c|c|c|c|c|c|}
                \hline
                Model & BB & BB+RW & Full & BB $f_r=50$~GHz & BB Xsuite \\ \hline
                $\hat{I}_1$ & $5.64 \pm 0.05$ & $5.32 \pm 0.15$ & $5.44 \pm 0.12$ & $6.14 \pm 0.14$ & $5.51 \pm 0.05$ \\ \hline
                $\hat{I}_2$ & $5.69$ & $5.71$ &  $5.82$ & $5.83$ &  $6.13$ \\ \hline
            \end{tabular}
        \end{small}
        \end{center}
\end{table}

\begin{figure}[h]
    \centering
    \includegraphics[scale=1]{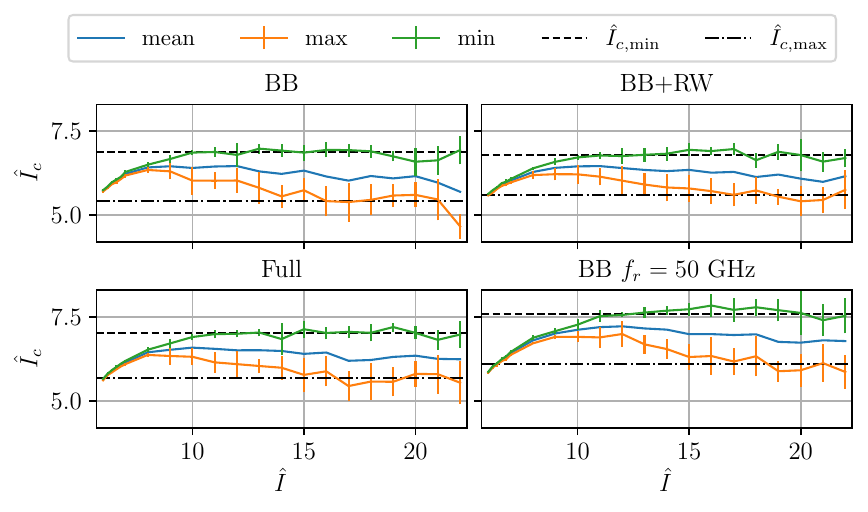}
    \caption{Dependence of the parameter $\hat{I}_c$ on $\hat{I}$ for the \texttt{elegant} simulation results.}
    \label{fig:I_c_dep}
\end{figure}

Using the Eq.~\eqref{eq:simga_MWI_len} dimensionless parameter $\hat{I}_c$ can be expressed and calculated for our further simulations.
Figure~\ref{fig:I_c_dep} shows the dependencies of $\hat{I}_c(\hat{I})$ calculated for the mean, maximum, and minimum values of the bunch energy spread in the turbulent-lengthening regime from the \texttt{elegant} simulation results.
It is evident from the plots that values of $\hat{I}_c$ for minimum energy spread are quickly become asymptotic, considering the spread.
Constant reached is denoted as $\hat{I}_{c,\mathrm{min}}$ and evaluated using values with $\hat{I}\geq 10$.
For maximum values of energy spread there is no clear asymptotic behavior.
However, starting from $\hat{I}=15$ values of $\hat{I}_c$ are close to being constant.
Therefore, the constant $\hat{I}_{c,\mathrm{max}}$---the value that $\hat{I}_c$ approaches at the maximum energy spread---was estimated using data points where $\hat{I}\geq 15$.

Table~\ref{tab:I_c_num} presents the values of $\hat{I}_c$ for the maxima and minima of the bunch energy spread.
The mean values are calculated as weighted averages accounting for the spread at each data point.
For each model, the error in determining the mean value is evaluated (denoted in the table by the operator ``err'').
Since the scatter in the energy spread observed in the simulations is not a determination error, but rather a physical variation from one quasi-period to the next, we also evaluate the corresponding spread in $\hat{I}_c$.
In the table, this spread is denoted by the operator ``sp''.

\begin{table}[h]
    \caption{Parameter $\hat{I}_c$ for the maximum and minimum energy spread in the turbulent-lengthening regime. The operator ``err'' denotes the error in determining the mean value from the data. The operator ``sp'' denotes the weighted average spread of the quantity.}
    \label{tab:I_c_num}
        \begin{center}
        \begin{small}
\begin{tabular}{|c|c|c|c|c|c|c|}
\hline
Model & $\hat{I}_{c,\mathrm{min}}$ & err($\hat{I}_{c,\mathrm{min}}$)  & sp($\hat{I}_{c,\mathrm{min}}$)  & $\hat{I}_{c,\mathrm{max}}$ & err($\hat{I}_{c,\mathrm{max}}$)  & sp($\hat{I}_{c,\mathrm{max}}$)  \\
\hline
BB & 6.87 & 0.05 & 0.19 & 5.42 & 0.15 & 0.54 \\
\hline
BB+RW & 6.79 & 0.04 & 0.18 & 5.61 & 0.13 & 0.38 \\
\hline
Full & 7.01 & 0.04 & 0.18 & 5.68 & 0.17 & 0.50 \\
\hline
BB $f_r=50$ GHz & 7.58 & 0.05 & 0.22 & 6.09 & 0.16 & 0.48 \\
\hline
\end{tabular}
        \end{small}
        \end{center}
\end{table}

Based on results from Table~\ref{tab:I_c_num}, it is evident that, although turbulent lengthening for the main model and modifications (BB, BB+RW, Full) was similar to the obtained $\hat{I}_c$, they are still greater than determination error of a mean value.
Still, turbulent lengthening for these models almost indistinguishable up to the accuracy of value spread of minimums and maximums, and is defined by the chosen broadband impedance model.
Choosing different resonant frequency for broadband impedance leads to the change of the dependence of turbulent lengthening on bunch current.
Although this change is not large, it is reliably detected when calculating $\hat{I}_c$ for the simulation data.

\section{Discussion of results}
\label{Sec:Discussion}
In standard numerical simulation of a vacuum chamber impedance, one typically obtains the dependence of impedance on frequency with small frequency step.
The maximum frequency is limited by several characteristic frequencies of the bunch. 
Typically, such a model has an inductive component that accounts for the cumulative effect of the high-frequency part of the impedance at low frequency. 
In the absence of any additional information, the reasonable solution is to use some effective impedance model that describes high-frequency part of the spectrum in numerical simulation. 

In this work, we used the broadband resonator impedance as such an effective model.
The advantage of this model is that it has only one free parameter, $\hat{\omega}_r$.
The threshold current and the growth rate of turbulent bunch lengthening depend weakly on $\hat{\omega}_r$ within a certain frequency range.
Still, the specific choice of $\hat{\omega}_r$ affects the results.
It is also important to note that the broadband impedance model provides a poor description of the actual impedance at very high frequencies, as the diffraction limit comes into play in this part of the spectrum~\cite{Heifets_diffraction_limit}.
Nevertheless, in numerical simulations, the behavior of the impedance at very high frequencies does not affect the result because the algorithm used to calculate the effect of the wake function on the bunch has a limit on the maximum frequency it can resolve (see Section~\ref{subsec:f_max}).

The addition of the impedance of the resistive wall and the remaining low-frequency component of the impedance to the broadband resonator impedance model does not significantly affect the MWI threshold current or the rate at which the bunch energy spread increases in the turbulent lengthening regime.
Nevertheless, this additional impedance leads to a further increase in bunch length due to the potential well distortion effect, which results in a longer bunch even in the turbulent lengthening regime.
In this case, the increase in length due to the impedance of the resistive wall is significant, whereas accounting for the remaining low-frequency part of the impedance leads to only a negligible additional lengthening of the bunch (see Section~\ref{subsec:Z_other}).

Within the framework of the impedance model we have chosen, we obtained several values for the MWI threshold current (Table~\ref{tab:I_th_num}).
Taking all values into account, we can summarize the results stating that, within the framework of the approach we have chosen, the dimensionless threshold current of a bunch for MWI is \hbox{$\hat{I}_\mathrm{MWI}=5.8\pm 0.5$}.
For the simulation parameters (Table~\ref{tab:parameters}), this corresponds to a bunch current of \hbox{$I_\mathrm{MWI}=1.37 \pm 0.12$}~mA.

In this work, we also obtained a value for the dimensionless parameter $\hat{I}_c$, which governs the rate at which the energy spread of the bunch increases in the turbulent lengthening regime. 
The dependence of the energy spread in this case is given by Eq.~\eqref{eq:simga_MWI_len}.
We obtained the parameter $\hat{I}_c$ for the maximum and minimum values of the energy spread (Table~\ref{tab:I_c_num}).
The value $\hat{I}_{c,\mathrm{min}}$, which corresponds to the minimum energy spread of a bunch over a quasi-period, can be understood as the dimensionless bunch current at which an explosive growth of the bunch occurs in phase space.
Moreover, for all the numerical impedance models considered, the value of $\hat{I}_c$ corresponding to minimal energy spread reached the respective level $\hat{I}_{c,\mathrm{min}}$ quite rapidly.
We also estimated the value of $\hat{I}_{c,\mathrm{max}}$, which corresponds to the maximum value of the energy spread of the bunch over the quasi-period.
In terms of its physical meaning, $\hat{I}_{c,\mathrm{max}}$ is a dimensionless bunch current at which the explosive growth of the bunch energy spread ceases.
The results obtained for these two types of $\hat{I}_c$ also demonstrate how significantly the growth rate of the bunch energy spread in the turbulent-lengthening regime varies for the two selected resonant frequencies of the broadband resonator model.

Although our results generally allow for a quantitative estimate of the microwave instability threshold and the rate of the turbulent bunch lengthening, we recognize that in an actual accelerator measurement results may differ significantly from those obtained in this simulation.
The primary reasons for potential discrepancies are the inaccuracy of the numerical impedance model, the use of an effective impedance model to describe its high-frequency component, and intrabeam scattering, which was not considered in this study.

Strictly speaking, the second problem can be resolved by using an impedance calculated up to high frequencies from geometric models of the vacuum chamber components.
In this case, it is possible to perform modeling of a short-range wake potential.
In this case, we will have an impedance model that extends to high frequencies, but with a large frequency step.
Nevertheless, this will be sufficient for a more accurate modeling of the microwave instability threshold and turbulent bunch lengthening.
We have already performed a test simulation for a simplified model of the beam position monitor and found that the maximum frequency for which calculations must be performed is approximately 400~GHz, with a characteristic impedance peak at a frequency of about 200~GHz.
If the impedance peak of other elements does not exceed this value, then at least $8 \cdot 10^6$ macroparticles will be required for the simulation.
Thus, moving to the next level of accuracy in the numerical simulation of this effect for the SRF ``SKIF'' will require a significant investment of computational resources and time.

We are currently working on recalculating the longitudinal impedances of the components in order to obtain an accurate model of the short-range wake function and, consequently, an impedance model that extends to high frequencies.
After calculating the impedance of all the main elements, we plan to repeat the numerical simulation of the microwave instability and turbulent bunch lengthening, using a more accurate impedance model.

It should also be noted that the final design of the SRF ``SKIF'' storage ring incorporates third-harmonic cavities, which will serve to lengthen the particle bunches.
These cavities will, in turn, make an additional contribution to the longitudinal impedance of the vacuum chamber.
Moreover, lengthening the bunches using an additional RF system will affect their shape since it is inaccurate to approximate the potential well created by a dual RF system as a parabolic potential well.
All of this will lead to a situation where, after the installation of an additional RF system, the conditions regarding microwave instability and turbulent bunch lengthening will change significantly.
Therefore, in the future, we will also perform calculations and simulations for a more accurate impedance model that accounts for the dual RF system.

\section{Conclusion}
Within the framework of the current impedance model for the vacuum chamber of the SRF ``SKIF'' storage ring, the dependence of the bunch length and the energy spread on the bunch current has been obtained for the design range of operating currents.
It has been found that the high-frequency components of the impedance make a decisive contribution to the development of the microwave instability and, consequently, to the turbulent bunch lengthening; in this work, these components are represented by an effective broadband resonator model.

The threshold current for the microwave instability has been obtained as \hbox{$I_\mathrm{MWI}=1.37 \pm 0.12$}~mA.
The rate of increase in the bunch energy spread in the turbulent-lengthening regime has also been evaluated.

Since the high-frequency components of the longitudinal impedance make a decisive contribution to the turbulent bunch lengthening, we plan to develop a numerical impedance model that extends to higher frequencies and repeat the simulations to refine our results.

\section{Acknowledgments}
This work was partially supported by the Ministry of Science and Higher Education of the Russian Federation within the governmental order for SRF SKIF Boreskov Institute of Catalysis (project FWUR-2025-0004).

\end{document}